\documentclass[fleqn,10pt]{olplainarticle}
\usepackage{xcolor}
\usepackage{algorithm}
\usepackage{indentfirst}
\usepackage{algpseudocode}
\usepackage{subcaption}

\title{Spectral Scaling and Synchronization Vulnerability under Structural Degradation in Cortical Networks}

\author[1]{A. Brandolff}
\author[2]{J. F. de Oliveira}
\author[1]{C. V. Abud\thanks{Corresponding author: \texttt{cabud@ufcat.edu.br}}}
\affil[1]{Instituto de Matemática e Tecnologia, Universidade Federal de Catalão, Catalão, Brazil.}
\affil[2]{Instituto Nacional de Pesquisas Espaciais, São José dos Campos, Brazil.}

\begin{document}

\flushbottom
\maketitle
\thispagestyle{empty}
\begin{abstract}
This study investigates how targeted structural degradation affects collective phase synchronization within the cat cerebral cortex connectome. By modeling cortical regions as coupled Kuramoto phase oscillators, we assess how progressive edge-weight reductions applied to top-ranked vital nodes disrupt macroscopic order and mesoscopic inter-modular communication. We demonstrate that the macroscopic synchronization transition under structural attack is optimally modeled by a symmetric two-parameter Logistic cumulative distribution function (CDF). We show that targeted topological attenuation delays the onset of synchronization and broadens the transition width. Remarkably, both the location (m) and scale (s) parameters scale linearly with the inverse of the adjacency matrix's largest eigenvalue across attack severities. Furthermore, using a centered first-order Taylor expansion around the transition midpoint, we derive a susceptibility-based analytical formulation that accurately pinpoints the critical coupling strength corresponding to maximum functional vulnerability. 
\end{abstract}

\section{Introduction}

Embracing network science as a formal mathematical framework for decoding the organization of real-world systems has proven essential for investigating domains ranging from social interactions~\citep{croft2008} and transportation infrastructures~\citep{kaiser2010} to power grids~\citep{Gastner2006} and brain connectomes~\citep{bullmore2009}. A major challenge in complex network analysis is understanding how global organization emerges and determining the specific role different node groups play in information propagation. This challenge is even more pronounced because many empirical networks exhibit intricate structural hierarchies and modularity. Consequently, defining and identifying vital nodes, i.e., elements that disproportionately govern network structure and function, carries important implications for collective dynamical processes, such as epidemic spreading~\citep{pastor2001, Zhang_2010, zhang2011node}, random walks~\citep{costa2007}, and synchronization~\citep{Pikovsky_Kurths_2001, arenas2006, ARENAS2008}.  

Synchronization processes are particularly significant in neuroscience, where they serve as fundamental mechanisms for functional communication and information integration across anatomically segregated brain regions. Empirical studies have shown that oscillatory phase synchronization underlies key cognitive functions, including memory formation~\citep{Axmacher2006Memory, Fell2011}, and large-scale cortical coordination during visual processing, as observed in local field potentials from the cat cerebral cortex~\citep{roelfsema1997}. In contrast, abnormal or excessive neural synchronization characterizes severe neurological and psychiatric disorders, including epilepsy, Parkinson's disease, schizophrenia, autism, and Alzheimer's disease~\citep{uhlhaas2006, Chen2007, Levy2000}. Thus, understanding how the structural connectome governs both the emergence and suppression of collective synchrony is essential for elucidating healthy brain function and the dynamical consequences of neuropathologies.

Given these clinical and functional implications, network science and computational neuroscience have extensively modeled how structural perturbations or external interventions affect cortical synchronization. For example, studies have examined random and targeted attacks via complete node removal (virtual lesions), showing that deleting anatomical hubs severely fragments global functional integration~\citep{honey2008, alstott2009, Vasa2015}. Additional approaches have explored perturbing the intrinsic oscillatory frequencies of hub regions~\citep{schimidt2015} or implementing active control schemes such as external time-periodic forcing, optogenetic-like light stimulation, and time-delayed feedback to suppress phase synchronization in the cat cerebral cortex~\citep{lameu2016}. However, most synchronization-suppression strategies still rely on random disruptions, uniform perturbations, or complete node deletion, rather than systematically using topological vital-node identification frameworks.
Accordingly, establishing a direct link between the topological classification of vital nodes and the resulting dynamics of collective synchronization remains an open area of investigation.

To examine how structural perturbations affect collective dynamics, the Kuramoto model of coupled phase oscillators has become a standard dynamical paradigm~\citep{kuramoto2005self, sakaguchi1986, strogatz2000, fonseca_abud}. Numerical simulations of Kuramoto oscillators on empirical structural connectomes have reproduced key features of resting-state functional connectivity, thereby demonstrating the impact of anatomical topology on collective phase synchronization~\citep{gomez2010, honey2008, schimidt2015}.

This study establishes a unified numerical and analytical framework that links topological node-ranking strategies to the synchronization resilience of the cat-cortex connectome. We apply progressive edge-weight reductions to the top-ranked vital nodes, as identified by structural centrality indices, to assess how targeted damage alters phase coherence at both macroscopic and mesoscopic scales. The entire synchronization transition for both intact and degraded networks is accurately described by a two-parameter Logistic cumulative distribution function (CDF), which reduces the complex collective response to a location parameter ($m$) and a scale parameter ($s$). Notably, both parameters scale linearly with the inverse of the largest eigenvalue of the perturbed adjacency matrix, indicating that topological degradation delays the onset of synchronization and broadens the transition width in direct proportion to spectral loss. Furthermore, a centered first-order Taylor expansion around the midpoint transition state yields a susceptibility-based analytical approximation for the synchronization drop, accurately identifying the critical coupling regime (peak) of maximum functional vulnerability. Throughout this work, the term structural perturbation (or perturbed network) refers strictly to a static, time-invariant modification of the connectivity weight matrix applied prior to the dynamical simulations, rather than a temporal or external time-dependent forcing on the oscillator phases.

The remainder of this paper is organized as follows. Section~\ref{sec:modulation} introduces the cat-cortex dataset. Section~\ref{sec:kuramoto} presents the Kuramoto dynamics, vital-node ranking indices, and synchronization results for suppressing connectivity at macroscopic and mesoscopic levels. Section~\ref{sec:PDF} details the Logistic CDF parameterization, spectral scaling laws with the inverse of the largest eigenvalue, and analytical identification of the peak vulnerability regime. Finally, Section~\ref{sec:conclusions} summarizes the main conclusions and outlines future perspectives.

\section{Modulation and properties of the cat-network} \label{sec:modulation}

\begin{figure}[H]
    \centering
    \includegraphics[width=0.85\linewidth]{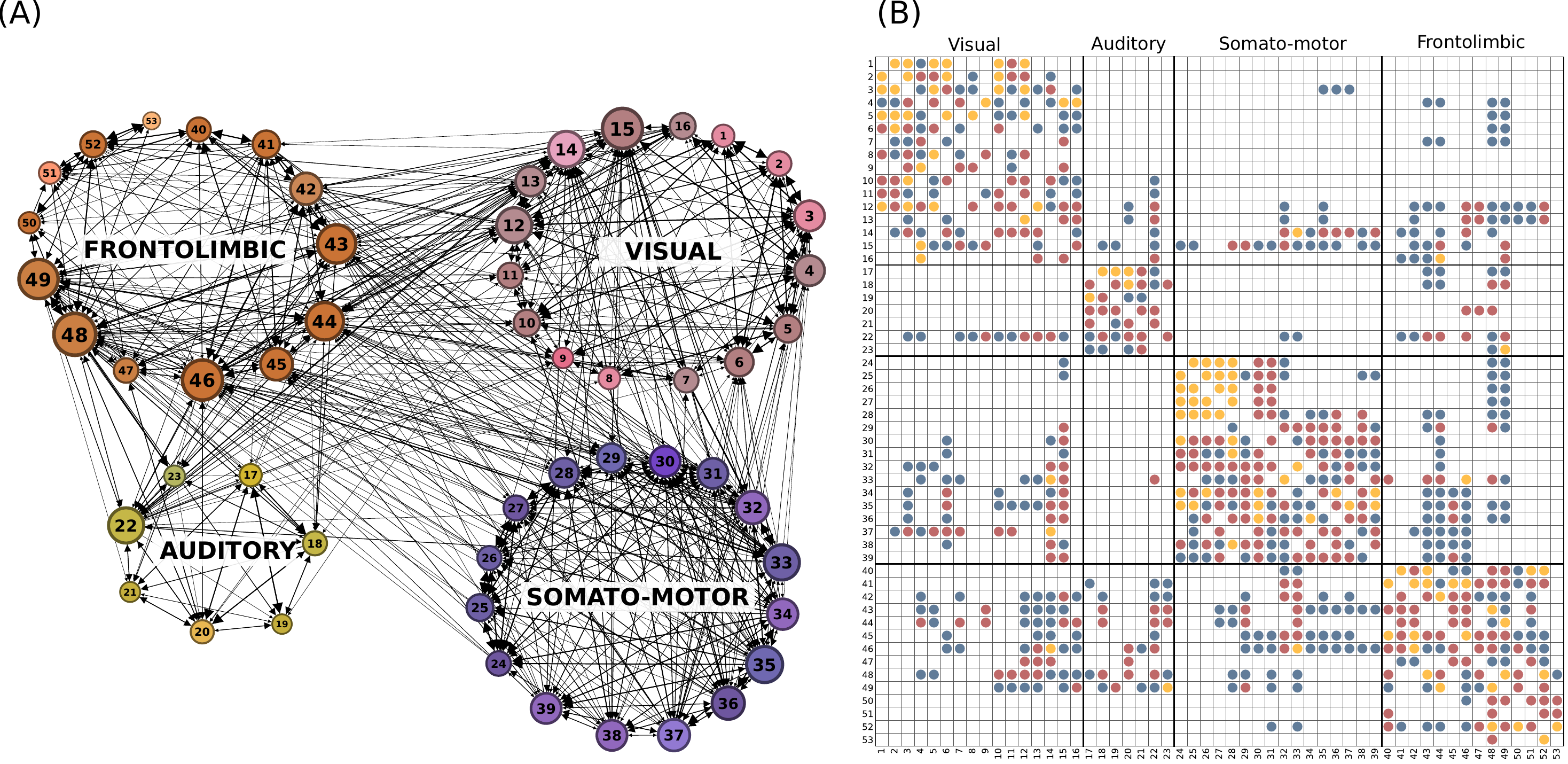}
    \caption{(A) Graph of the cat-cortex. In the graph, the nodes represent the cortical sub-areas of the cerebral lobe: visual, auditory, frontolimbic, and somato-motor. (B) Representation of the weight matrix, where colors indicate the connection density (blue: 1, red: 2, yellow: 3). }
    \label{fig:rede_adjMatrix}
\end{figure}

In the present work, we investigate the role of vital nodes in the synchronization process in the
connectome network of cats' brains. The cat connectivity dataset was first provided by Scannell et al. in 1995 and comprises 
a set of detailed connectivity resulting from a literature search of anatomical tracing studies in the cat cortex including 
information about the directionality of the connections \cite{scannell1995analysis}. The cat-brain network consists of $N = 53$ cortical sub-areas (nodes) interconnected by $L=826$ directed axon fiber pathways (edges). The connections are weighted according to the
axonal density of the projections between areas and classified as 1 (weak), 2 (intermediate strength), or 3 (strong). 
As illustrated in Fig. \ref{fig:rede_adjMatrix} (A), these cortical regions are functionally segregated into four major cerebral lobes, namely: visual (nodes 1-16), auditory (nodes 17-23), somatosensory-motor (nodes 24-39), and frontolimbic (nodes 40-53).

A topological analysis of the cat-cortex network reveals interesting structural features.
From the 826 connections, 470 connect two areas in
the same cluster (internal), and 356 connect two areas in distinct clusters (external). Furthermore, $73\%$ of these connections are reciprocal, although not always with the same intensity (note from Fig. \ref{fig:rede_adjMatrix} (B) that $w_{ij}$ is not necessarily equal to $w_{ji}$).
Such connections result in a large connection density of $\rho = L/N(N-1) \approx 0.3$.
The functional modules themselves exhibit remarkably intra-modular connection densities,
$\rho_{\alpha\alpha}= \sum_{j\in \alpha}^{N_{\alpha}} \sum_{i \in \alpha}^{N_{\alpha}} a_{ij}/N_{\alpha}(N_{\alpha}-1)$: the temporal module is the most densely connected internally, $\rho_{tt} \approx 0.81$, followed by the parietal, $\rho_{pp} \approx 0.74$, frontal, $\rho_{ff} \approx 0.65$, and occipital, $\rho_{oo} \approx 0.58$. Another interesting characteristic of the cat-network is its short average path length $l=1.83$, which implies that, within the network, a node is highly accessible to all other nodes regardless of the origin. Indeed, 87.4$\%$ of all pairs of nodes are connected through one or two paths, and the most
distant node is separated from some origin only by four paths \cite{zamora2009graph}.

Fig. \ref{fig:rede_adjMatrix}(B) displays the weighted adjacency matrix of the cat-network, $W=w_{ij}$, where the connections are classified according to axonal density: weak or sparse connections (weight 1, blue), intermediate connections (weight 2, red), and strong or dense connections (weight 3, yellow). The diagonal blocks of the matrix visually confirm that regions within the same functional module exhibit much higher internal connection density than the sparse external connections between different modules.

\section{Kuramoto Model in Networks} \label{sec:kuramoto}

The Kuramoto Model simulates the dynamic behavior of a set of coupled oscillators. In complex networks, the evolution of each oscillator's phase, $\theta_i$, is governed by its interaction with its direct neighbors~\cite{kuramoto2005self}:
\begin{equation}\label{eq:kuramoto_network}
    \dot\theta_i = \omega_i + \lambda \sum_{j=1}^{N} A_{ij} \sin(\theta_j - \theta_i),
\end{equation}
where $\theta_i(t)$ and $\omega_i$ are the phase and natural frequency of the oscillator $i$, $\lambda$ is the coupling strength, and $A_{ij}$ are the elements of the adjacency matrix.

To quantify the level of synchronization in the system, a global order parameter, $r(t)$, is typically introduced. It is derived from the complex mean field according to  \cite{sakaguchi1986, strogatz2000}:
\begin{equation}
    z(t) = r(t)e^{i\psi(t)} = \frac{1}{N}\sum_{j=1}^{N}e^{i\theta_{j}(t)},
\end{equation}
where $r(t) \in [0, 1]$ measures the phase coherence ($r \approx 0$ indicates incoherence and $r \approx 1$ indicates full synchronization), and $\psi(t)$ represents the average phase of the collective oscillation.

Since each oscillator is represented as a phasor $e^{i\theta_j}$ on the complex unit circle, the order parameter $z(t)$ corresponds to the centroid of the population \cite{strogatz2000}.
When the system behaves incoherently, the phases are scattered uniformly around the circle, causing the vector sum to vanish ($r \approx 0$). Conversely, as the coupling strength $\lambda$ increases and the system enters the synchronized regime, the phases cluster around the mean phase $\psi$, and the magnitude of the order parameter approaches unity ($r \to 1$). For more in-depth information on the Kuramoto model, 
see Ref. \cite {fonseca_abud}.

However, in complex networks with a modular structure, the global average might obscure local dynamics. Therefore, an edgewise synchrony metric, $C_{ij}$, is employed to describe the interaction between specific node pairs over a time interval $\Delta t$:

\begin{equation}\label{C}
    C_{ij} = \frac{1}{\Delta t} \left| \sum_{t}^{t+\Delta t} e^{i[\theta_i(t) - \theta_j(t)]} \right|.
\end{equation}

By averaging these synchronization levels across the entire network, we obtain the parameter $r_{link}$, which represents the fraction of synchronized links or the average edgewise synchrony \cite{gomez2007paths, gomez2007synchronizability,gomez2010, schimidt2015}:

\begin{equation}\label{r_linl}
    r_{link} = \frac{1}{N(N-1)} \sum_{i,j}C_{ij}.
\end{equation}

\begin{figure}[H]
    \centering
    \includegraphics[width=0.75\linewidth]{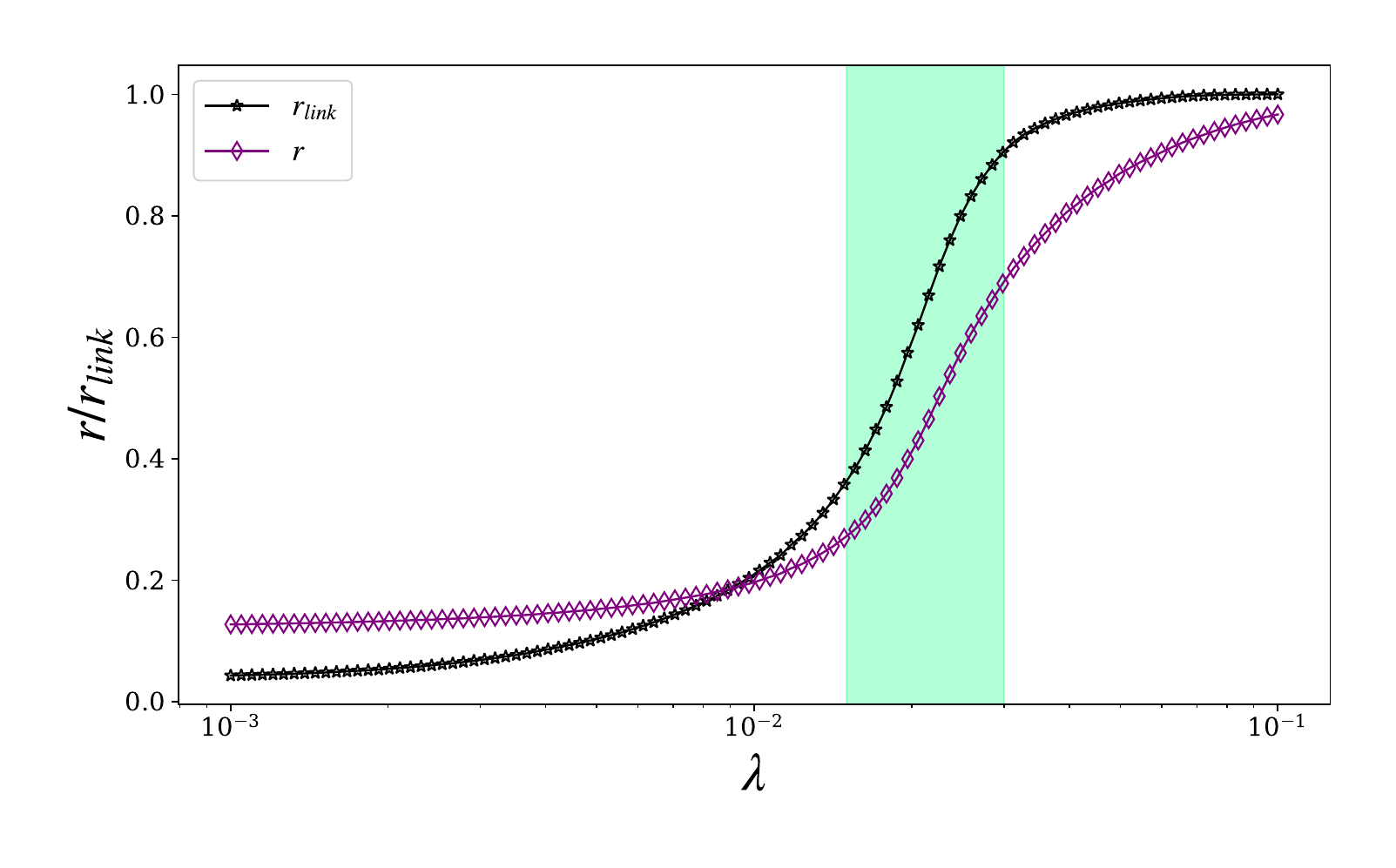}
    \caption{Kuramoto order parameter $r$ and the fraction of
synchronized links $r_{link}$ as the coupling strength is increased for the cat-cortex network. The colored region corresponds
to the onset of synchronization.}
    \label{fig:sinc_curves_a_amplied}
 \end{figure}

In Fig. \ref{fig:sinc_curves_a_amplied} we show the evolution of the Kuramoto order parameter, $r$, and the
fraction of links that are synchronized, $r_{link}$, as a function of coupling strength, $\lambda$, for the cat-cortex network. In all our simulations, each node was assigned a random initial phase, $\theta \in [-\pi, \pi]$, and a random internal frequency, $\omega \in [-1,1]$, both uniformly distributed. We conducted $10^{4}$ experiments, each run until $\Delta t = 700$ with a transient time of $\tau = 300$. 

From Fig~\ref{fig:sinc_curves_a_amplied} we note that both $r$ and $r_{link}$ captures the synchronization process taking values $\lambda \in [0,1]$. The transition from incoherent to globally synchronized, given by the critical coupling strength, is estimated to lie in the interval $0.015 \leq \lambda_{c} \leq 0.030$.

The global order parameter, $r$, measures the phase coherence of a population of $N$ oscillators. Theoretically, in the thermodynamic limit ($N\rightarrow \infty$), the order parameter should vanish in the incoherent regime; however, in finite systems, statistical fluctuations in random phases generate noise proportional to $N^{-1/2}$.
In contrast, the $r_{link}$ is derived from the complex coherence between connected pairs, $C_{ij}$
, calculated over a sufficiently long time interval $\Delta t$. Because $r_{link}$ relies on the temporal integration of phase differences, incoherent oscillations tend to cancel out over time, leading $C_{ij}$ to converge to values much closer to zero as the integration time increases. Therefore, while the global parameter $r$ exhibits a considerable residual value in small complex networks due to finite-size effects, $r_{link}$
is a refined metric that filters this incoherence through temporal averaging, yielding values below the noise threshold of $r$ in the subcritical coupling regime.

The global order parameter, $r$, and the link-based order parameter, $r_{link}$, together characterize the system's macroscopic synchronization~\citep {gomez2010, schimidt2015}. Beyond global dynamics, synchronization can also be investigated at the mesoscopic (modular) level by examining clusters of nodes organized according to their functional roles. Assessing the tendency of specific modules to synchronize requires classifying pairwise interactions as either synchronized or unsynchronized.

To operationalize this classification, we construct a theoretically equivalent system that shares the same macroscopic value of $r_{link}$. In a network with $L$ directed links, this equivalent state comprises $\lfloor L \times r_{\mathrm{link}} \rfloor$ pairs of perfectly phase-locked oscillators and $L - \lfloor L \times r_{\mathrm{link}} \rfloor$ completely incoherent pairs, represented by a binary synchronization matrix $F_{ij}$:
\begin{equation}
    F_{ij}=
    \begin{cases}
    1, \quad  \text{$L\times r_{link}$ largest elements of $C_{ij};$}            \\
    0, \quad \text{otherwise.} 
    \end{cases}
\end{equation}
where $C_{ij}$ denotes the time-averaged pairwise phase coherence matrix defined in Eq.~(\ref{C}). Thus, the number of active entries in $F$ matches the fraction of synchronized connections prescribed by $r_{link}$, classifying the most strongly correlated node pairs as synchronized and the remaining ones as unsynchronized.

To calculate synchronization levels independent of initial conditions, we average over $\eta$ iterations using different initial conditions ${\theta_i(0)}$ and different natural frequencies ${\omega_i}$. For this purpose, the average of the set of binary synchronization matrices ${F^{(l)}}$ ($l = 1, 2, \dots, \eta$) over the different iterations is computed to obtain the mean degree of synchronization between nodes, referred to as the dynamical correlation between nodes, given by:

\begin{equation}
    r_{ij} = \frac{1}{\eta} \sum_{l=1}^{\eta} F_{ij}^{(l)}, \label{eq:dynamic_correlation}
\end{equation}
where Eq.~(\ref{eq:dynamic_correlation}) reflects the probability of nodes $i$ and $j$ being in synchrony, and $\eta$ is the number of iterations.

\subsection{Strategy for Ranking Vital Nodes and Suppressing Connectivity}

In general, a node is considered vital if it has strong capacity to spread information through the network.
Therefore, to assess node relevance in the synchronization process, we ranked the nodes and reduced the weights of all connections for the top 10 ranked nodes to 50\%. Importantly, this weight reduction constitutes a purely structural perturbation, i.e., the degraded adjacency matrix remains fixed throughout the entire time integration of the Kuramoto equations, with no time-varying perturbations applied to the system dynamics.

To identify and rank the nodes, we selected four network metrics as benchmark indices: Entropy ($S_{i}$) \cite{freitas2019detailed}, Variation Entropy ($\Delta S_{i}$), Adjacency Information Entropy ($AE_i(\theta$))~\cite{xu2020}, and Hypertext Induced Topic Search (HITS) \cite{kleinberg1999authoritative}.
Briefly, Network Entropy, also known as Shannon Entropy, is based on the probability that a random walker moves from one node to another. The Variation Entropy quantifies the difference between the entropy of the intact network and that of the network after removing a specific node. Adjacency Information Entropy  extends Shannon Entropy by introducing a weighting parameter $\theta$ (set here to $\theta = 0.60$) that balances the influence of in-degree and out-degree. Finally, the HITS (Hyperlink-Induced Topic Search) algorithm , originally developed for ranking web pages, assigns two scores to each node—Hub and Authority, based on the mutual reinforcement logic that good hubs point to good authorities, and good authorities are pointed to by good hubs.

Table~\ref{tab:rank} lists the top 10 vital nodes in the cat-cortex network ranked by their score according to $S(i)$, $\Delta S(i)$, $AE_{i}$, and HITS. Note that all metrics identify nearly identical node sets, differing only in their relative ordering. Indeed, the four benchmark metrics identified 13 different vital nodes: 3 in the visual region, 1 in the auditory, 3 in the somato-motor, and 6 in the frontalimbic region. In the cat cortex network, the metrics consistently identified the vital nodes, as nodes with high capillarity were clearly defined.   As shown in Table~\ref{tab:prop}, the structural properties of the selected nodes, particularly their in-degree and out-degree distributions, are high. In addition, a comparative analysis of the benchmark scores shows that these nodes reach diverse regions of the network. Thus, without loss of generality, any of these metrics can identify the network's vital nodes.

\begin{table}[H] 
\caption{Top-10 ranking nodes for the cat - cortex according $S_{i}$ (Entropy), $\Delta S_{i}$ (Variation Entropy), $AE_{i}$ (Adjacency Entropy) and HITS.} 
\centering  \footnotesize \label{tab:rank} 
\begin{tabular}{lcccc} 
\hline 
\multicolumn{1}{c}{Ranking} & $S_{i}$ & $\Delta S_{i}$ & $AE_i(\theta=0.60)$ & HITS  \\
\hline
1  & 46 & 48 & 48 & 46 (A) \\
2  & 35 & 49 & 49 & 35 (A) \\
3  & 15 & 15 & 15 & 44 (H) \\
4  & 43 & 46 & 44 & 15 (A) \\
5  & 48 & 43 & 46 & 49 (H) \\
6  & 22 & 44 & 43 & 33 (A) \\
7  & 12 & 22 & 14 & 48 (H) \\
8  & 45 & 12 & 12 & 43 (A) \\
9  & 33 & 14 & 22 & 14 (H) \\
10 & 14 & 35 & 33 & 32 (H) \\
\hline 
\bottomrule 
\end{tabular} 
\end{table}

\begin{table}[H] 
\caption{Structural and centrality metrics for the 13 distinct vital nodes obtained from the union of the top-10 rankings in Table~\ref{tab:rank}: in-degree, out-degree, HITS (Authority and Hub), Network Entropy ($S_i$), Delta Entropy ($\Delta S_i$), and Adjacency Information Entropy ($AE_i$, $\theta = 0.60$). Cortical regions: Visual (1–16), Auditory (17–23), Somato-motor (24–39), and Frontolimbic (40–53).} 
\centering \footnotesize \label{tab:prop} 
\begin{tabular}{lccccccccc} 
\hline 
\multicolumn{1}{c}{Node}  & in-degree & out-degree & Authority & Hub &  $S_i$  &  $\Delta S_i$  &   $AE_i(\theta=0.60)$ \\
\hline
12   & 26 & 20 & 0.029712 & 0.022710 & 0.824575 & 0.021786 & 0.966956  \\
14   & 24 & 23 & 0.029440 & 0.030272 & 0.804317 & 0.021137 & 1.060110   \\
15   & 29 & 28 & 0.034357 & 0.033570 & 0.852212 & 0.024791 & 1.490079 \\
22   & 26 & 20 & 0.028518 & 0.022997 & 0.824575 & 0.022764 & 0.983797 \\
32   & 20 & 20  & 0.025336 & 0.027241 & 0.758175 & 0.019447 & 0.846320   \\
33   & 25 & 21 & 0.034068 & 0.029683 & 0.814649 & 0.020282 & 0.900529 \\
35   & 29 & 19 & 0.038202 & 0.026655 & 0.852212 & 0.020562 & 0.810973   \\
43   & 28 & 25  & 0.033526 & 0.031552 & 0.843331 & 0.023193 & 1.304215 \\
44   & 23 & 28 & 0.027409 & 0.035741 & 0.793546 & 0.022867 & 1.412786  \\
45  & 26 & 13 & 0.033174 & 0.018333 & 0.824575 & 0.018710 & 0.526754  \\
46   & 34 & 24 & 0.039636 & 0.031946 & 0.884913 & 0.023817 & 1.257390  \\
48   & 27 & 34 & 0.029981 & 0.033656 & 0.834126 & 0.032509 & 2.144196 \\
49  & 23 & 32 & 0.025952 & 0.034104 & 0.793546 & 0.026916 & 1.895303  \\
\hline 
\bottomrule 
\end{tabular} 
\end{table}

\subsection{Macroscopic and Mesoscopic Synchronization}

\begin{figure}[h]
    \centering
    \includegraphics[width=1.0\linewidth]{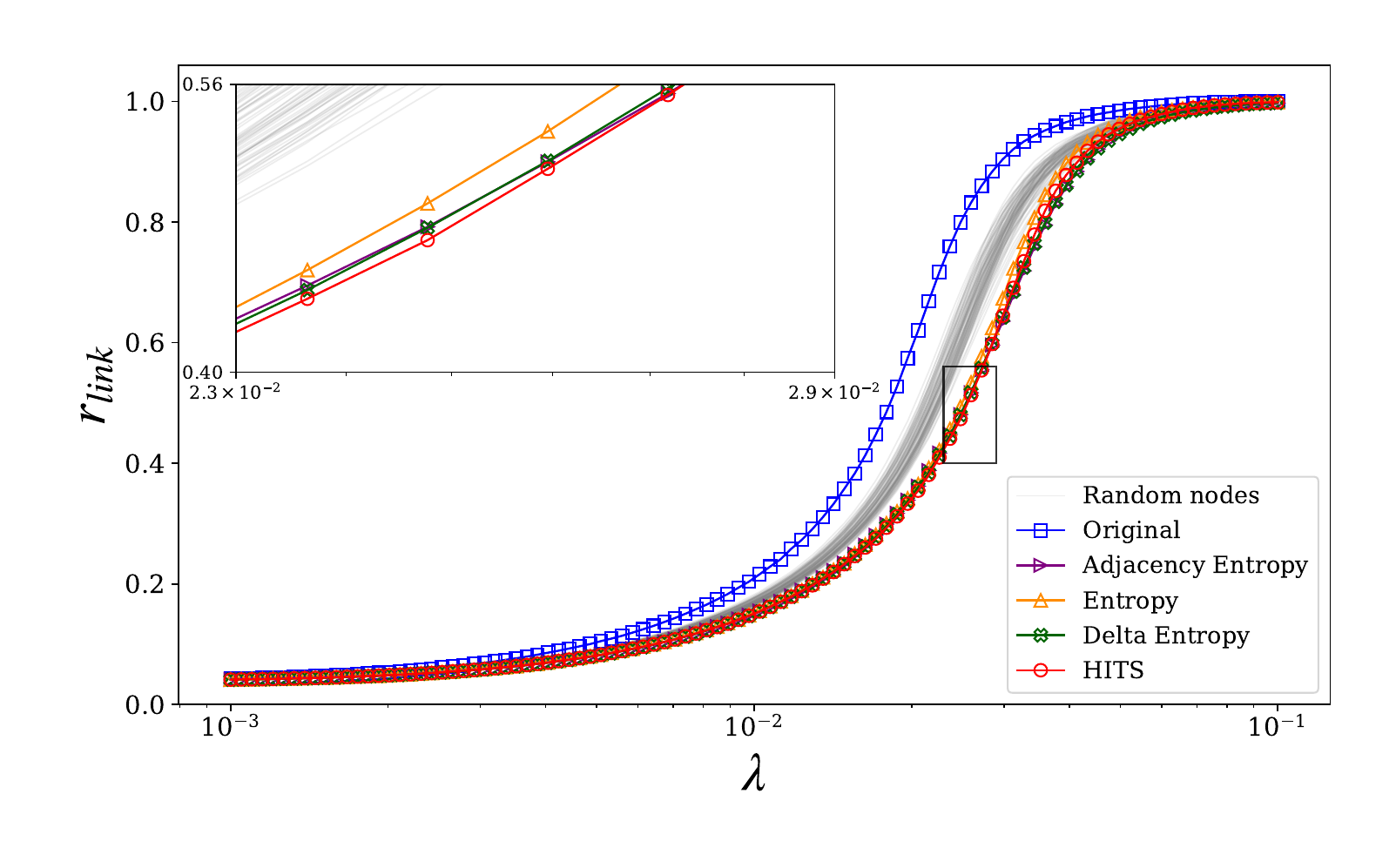}
    \caption{$r_{link}$ The fraction of
synchronized links $r_{link}$ for the cat-cortex network. The blue curve represents the $r_{link}$ of the intact cat-cortex network; the purple, orange, green and red curves represent the cat-network with weight attenuation in the 10 vital nodes ranked by the four benchmark indices; and the gray curves are 100 simulations of the cat-network with perturbation in ten nodes randomly chosen. The amplification square shows the similarity of the results presented by the four benchmark indices.}
    \label{fig:sinc_curves_rlink}
 \end{figure}

Figure \ref{fig:sinc_curves_rlink} shows how $r_{link}$ evolves as a function of coupling strength for the Kuramoto model on the cat-cortex network.
The cases depicted in Fig. \ref{fig:sinc_curves_rlink} are: \textit{i)} the original cat-network (blue curve), i.e., the cat cortex network with no perturbation, \textit{ii)} the cat-network with perturbation in the 10 vital nodes ranked by the four benchmark indices, and \textit{iii)} the cat-network with perturbation in ten nodes randomly chosen (100 gray curves). 
As expected, all indices used to rank the 10 vital nodes consistently reduced synchronization levels, requiring a higher coupling level to achieve a relevant level of synchronization in the system. In other words, the criticality zone for the synchronization process shifts to higher coupling values.

In our analysis of the network’s synchronization dynamics using the Kuramoto model, we observed a counterintuitive phenomenon in identifying vital nodes. Specifically, we compared the impact of perturbing the top ten nodes identified by the benchmark centrality indices computed using both the binary adjacency matrix ($a_{ij}$) and the weighted matrix ($w_{ij}$). Surprisingly, reducing the edge weights of the top nodes ranked by all indices produced a slightly more efficient reduction in the macroscopic order parameter than the equivalent perturbation applied to the nodes identified by the weighted variant. In particular, the best result for Adjacency Entropy with $\theta=0.6$ and no weight matched the case $\theta=65$ with weight.  Although one might expect edge weights to represent interaction influence better, the system’s dynamical response showed otherwise. This disagreement can be elucidated by examining the structural properties of the selected nodes, particularly their in-degree and out-degree distributions (see Tab.~\ref{tab:prop}). A comparative analysis revealed that, in general, all benchmark indices successfully identified nodes with substantial topological capillarity. These nodes exhibit high connectivity and serve as topological bridges connecting diverse regions of the network. Conversely, when we consider $w_{ij}$ instead of $a_{ij}$, the indices seem to favor nodes with high connection weights but significantly lower overall degrees. Consequently, the weighted metric tends to prioritize nodes embedded within strongly connected, localized clusters rather than those with global reach.

In coupled phase oscillators, this topological distinction is critical to understanding the breakdown of global synchronization. Nodes with high topological capillarity utilize their extensive reach to entrain the network mean field. When their incident-edge weights are halved, many inter-modular pathways are compromised, disrupting global phase coherence. In contrast, the high-weight nodes favored by the weighted metrics primarily sustain localized coherence. Because their baseline coupling strengths are exceptionally strong, a $50\%$ reduction often fails to push their local interactions below the critical threshold needed to disrupt intra-cluster synchrony.  While not necessarily generalizable to arbitrary network topologies, this phenomenon reflects an intrinsic structural characteristic of the cat cortex architecture, where global inter-modular reach plays a more decisive role in sustaining macroscopic synchronization than localized coupling intensity.

\begin{figure}[H]
    \centering
    \includegraphics[width=1.0\linewidth]{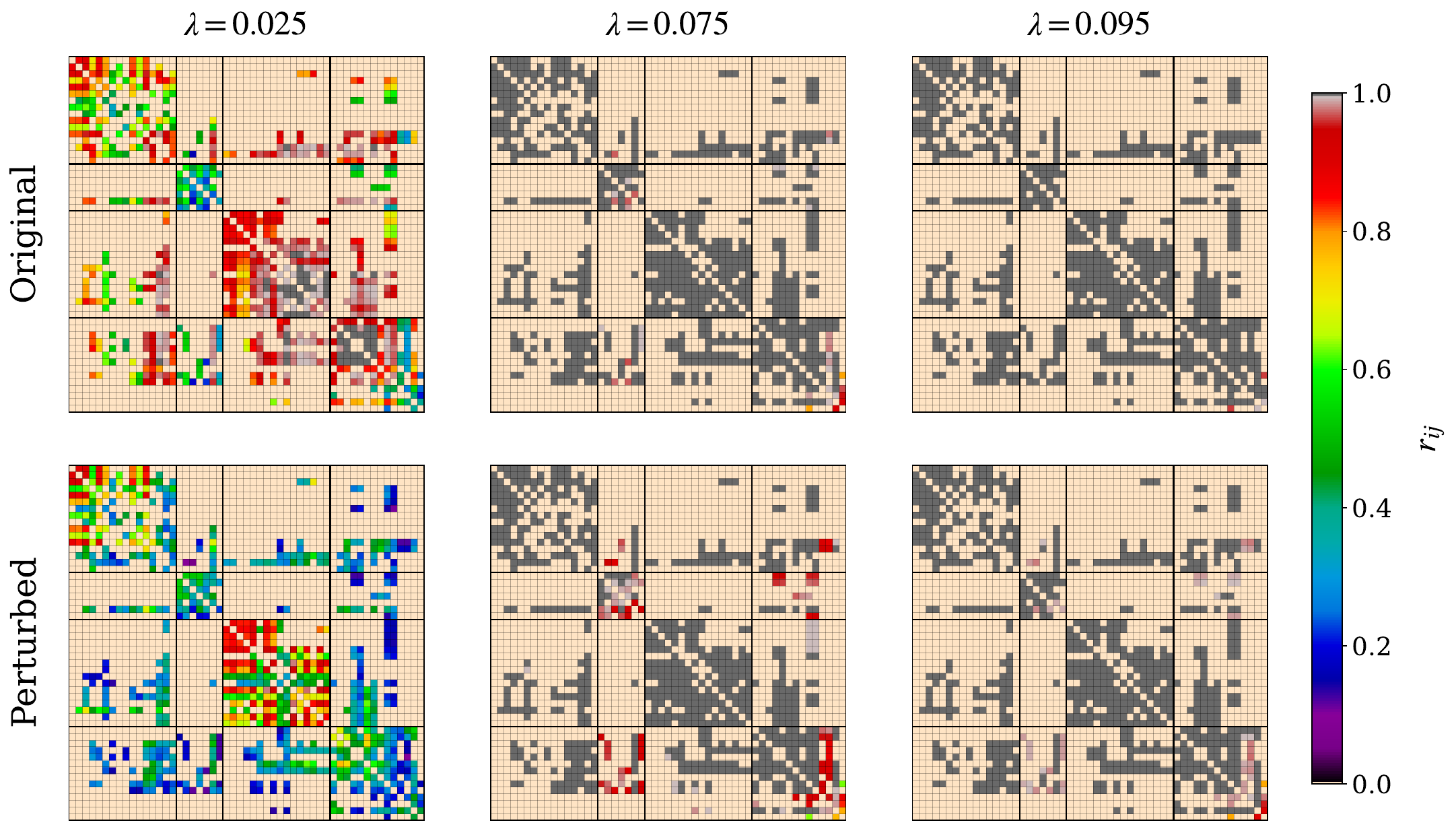}
    \caption{Dynamic correlation matrix $r_{ij}$ for the original (top row) and perturbed (bottom row) cat-cortex networks across increasing coupling strengths: $\lambda = 0.025$ (left), $\lambda = 0.075$ (center), and $\lambda = 0.095$ (right). Each pixel represents the interaction between two cortex modules, and $r_{ij}$ corresponds to a color code.}
    \label{fig:matrix_sinc}
\end{figure}

To illustrate the evolution of synchronization between connections and the effect of the reduction strategy on vital nodes at the mesoscopic scale, we calculated the dynamic correlation matrices $r_{ij}$ (Eq.~\ref{eq:dynamic_correlation}) of the cat-cortex network. We compared the original and perturbed networks (ranked via HITS) across three coupling regimes: $\lambda = 0.025$, $0.075$, and $0.095$. In Fig. \ref{fig:matrix_sinc}, each matrix shown  represents an average over $10^{4}$ realizations with $\theta \in [-\pi,\pi]$ and $\omega \in [-1,1]$. Accounting for a transient level of synchronization ensures that synchrony in the pairs present in $r_{ij}$ exists only in nodes whose oscillatory behavior converges to full synchronization.  Accordingly, each element $r_{ij}$ is displayed as a pixel, with its value mapped to a color palette. For $\lambda = 0.025$, the degradation severely suppresses coherence across both intra- and inter-modular links, shifting the matrix elements from high synchronization (red/gray) toward incoherent states (blue/green). At $\lambda = 0.075$, while the intact network is nearly fully synchronized (gray, $r_{ij} \approx 1$), the perturbed configuration shows pronounced localized resistance; the dense core modules remain locked in gray. In contrast, the smaller peripheral modules and inter-modular bridges lose coherence sharply (highlighted by the red clusters). Even at strong coupling ($\lambda = 0.095$), residual desynchronization persists not only along inter-modular pathways, but also within specific intra-modular regions, such as the peripheral frontolimbic sub-areas and the auditory module. In the frontolimbic module, this local resistance arises directly from the high concentration of degraded vital hubs (five of the top ten HITS-ranked nodes, namely 43, 44, 46, 48, and 49), whose weight attenuation weakens internal support to peripheral nodes. Conversely, since HITS directly targeted no auditory node, the persistent intra-modular desynchronization in the auditory quadrant reflects an indirect disruption of inter-modular entrainment caused by the degraded pathways connecting it to those external vital hubs.

\section{Approximation with Logistic Distribution} \label{sec:PDF}

Although targeted attacks on vital nodes increase the critical coupling strength required for global synchronization, the order parameter maintains a sigmoidal profile across all perturbation levels. This parametric shift reveals that the damaged network's behavior can be mathematically derived from the unperturbed state. To identify the most accurate analytical baseline, we evaluated six candidate cumulative distribution functions (CDFs). We fitted each model to the original $r_{link}$ curve and compared them using the coefficient of determination ($R^2$), Root Mean Square Error (RMSE), and maximum absolute deviation ($D$). Table \ref{tab:cdf_comparison} provides the detailed results.

\begin{table}[t]
\centering
\renewcommand{\arraystretch}{1.3} 
\caption{Comparison of Cumulative Distribution Functions (CDFs) for modeling the macroscopic synchronization transition of the intact feline cortex, using uniformly spaced sampling points. The standard Logistic distribution provides the best fit, with the highest variance explained ($R^2$) and the lowest Maximum Absolute Error ($D$).}
\label{tab:cdf_comparison}
\begin{tabular}{llccc}
\hline\hline
\textbf{Distribution} & \textbf{Fitted Parameters} & \textbf{$R^2$} & \textbf{RMSE} & \textbf{Max Error ($D$)} \\ 
\hline
\textbf{Standard Logistic} & 
\begin{tabular}{@{}l@{}} $\mathbf{m = 0.01775}$ \\ $\mathbf{s = 0.00565}$ \end{tabular} & 
\textbf{0.9994} & \textbf{0.0098} & \textbf{0.0236} \\

Normal & 
\begin{tabular}{@{}l@{}} $\mu = 0.01774$ \\ $\sigma = 0.00965$ \end{tabular} & 
0.9990 & 0.0124 & 0.0328 \\

Weibull & 
\begin{tabular}{@{}l@{}} $\lambda = 0.02078$ \\ $k = 1.89672$ \end{tabular} & 
0.9928 & 0.0333 & 0.0546 \\

Gompertz & 
\begin{tabular}{@{}l@{}} $b = 0.01360$ \\ $c = 0.00927$ \end{tabular} & 
0.9940 & 0.0303 & 0.0667 \\

Log-Logistic & 
\begin{tabular}{@{}l@{}} $\alpha = 0.01652$ \\ $\beta = 2.79372$ \end{tabular} & 
0.9842 & 0.0492 & 0.0772 \\

Log-Normal & 
\begin{tabular}{@{}l@{}} $\mu = -4.10738$ \\ $\sigma = 0.60154$ \end{tabular} & 
0.9824 & 0.0520 & 0.0803 \\
\hline\hline
\end{tabular}
\end{table}

From Table \ref{tab:cdf_comparison}, it is notable that the Standard Logistic and the Normal models showed very similar results. Unlike the other four distributions, both distributions are centrally symmetric, and their probability density functions (PDFs) are bell-shaped and symmetric around their midpoints. This behavior indicates that the Kuramoto phase transition in the cat-cortex network is symmetric, i.e., the network reaches global synchronization with the same geometric curvature that it leaves the disordered state. Note also from Table~\ref{tab:cdf_comparison} that the parameter $\mu$ of the Normal CDF matches the $m$ parameter of the Logistic CDF to almost the fourth decimal place. The Logistic CDF likely agrees better with the simulation because it has slightly heavier tails than the Normal distribution, allowing it to fit the asymptotic behavior at the bottom and top of the coupling range $0.001$ to $0.1$.  

The standard Logistic CDF is given by:

\begin{equation}
\label{eq:CDF}
F(\lambda) =\frac{1}{1 + \exp{(m-\lambda)/s}},
\end{equation}
where $(m;s)\in \mathbb{R}$ are the location and the scale parameter, respectively. This CDF comes from the Logistic probability density function:

\begin{equation}\label{eq:PDF}
f(\lambda) =  \frac{\exp\left(\frac{m - \lambda}{s}\right)}{s \left[ 1 + \exp\left(\frac{m - \lambda}{s}\right) \right]^2}.
\end{equation}

\begin{figure}
    \centering
    \includegraphics[width=0.85\linewidth]{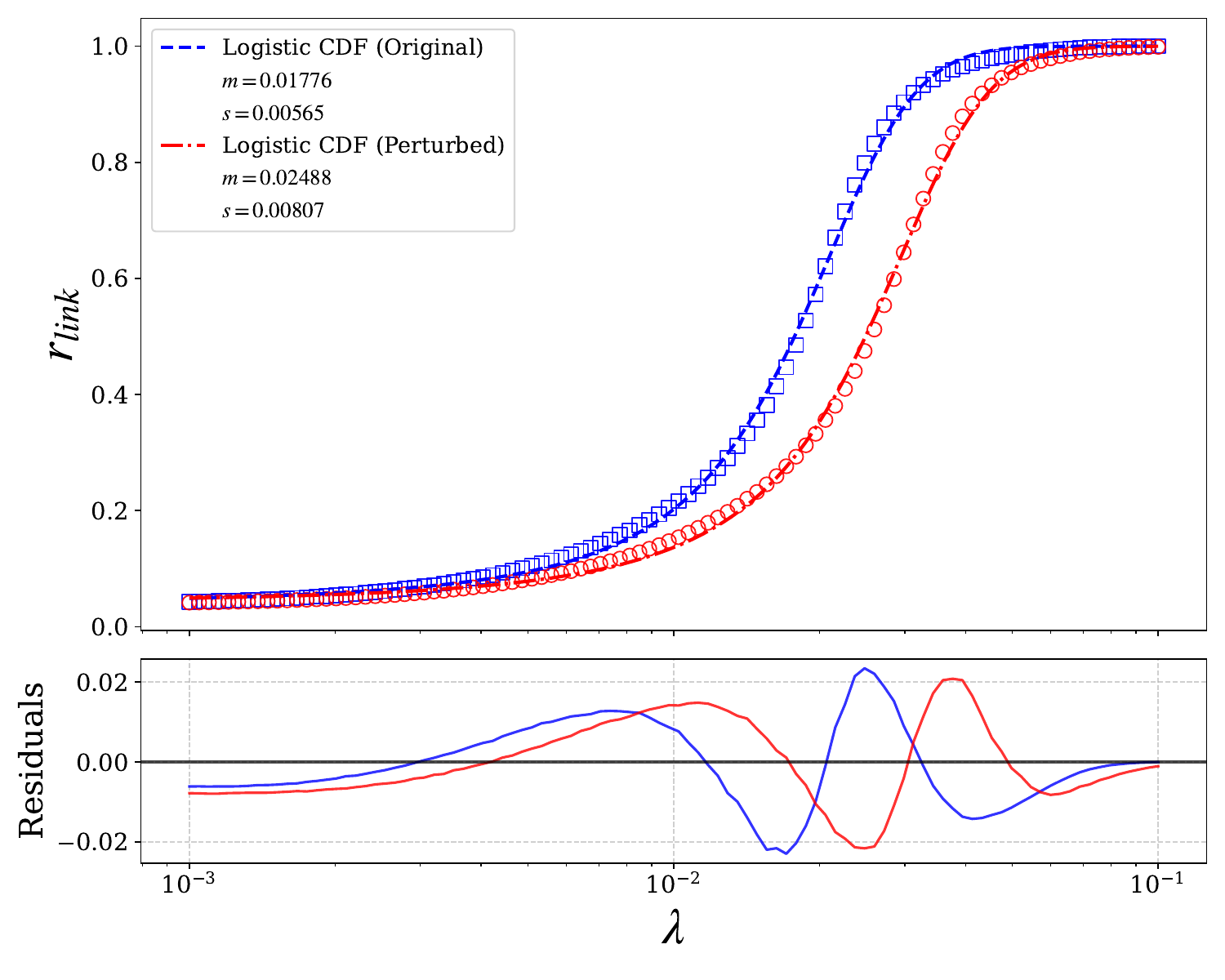}
    \caption{Synchronization profile $r_{\mathrm{link}}(\lambda)$ as a function of the coupling strength $\lambda$ for the original cat cortex network (blue squares) and the perturbed configuration with a $50\%$ weight reduction applied to the top 10 vital nodes (red circles). The dashed and dash-dotted lines represent the corresponding Logistic CDF fits. The bottom panel shows the fitting residuals across the coupling range.}
    \label{fig:cdfs}
\end{figure}

Figure~\ref{fig:cdfs} shows the order parameter $r_{link}(\lambda)$ for the Kuramoto model on the original cat-cortex network and the perturbed case fitted with the Logistic CDF. According to Fig. \ref{fig:cdfs}, across the entire coupling domain $\lambda \in [0.001, 0.1]$, the standard Logistic distribution provides a good description of the order parameter ($r_{link}$) for both the baseline intact network and the perturbed configuration, wherein the top 10 vital nodes undergo a 50$\%$ reduction in their connections. The fitting results show a shift in the location parameter, from  $m = 0.01776$ to $m = 0.02488$. This quantitative increase supports the hypothesis that attacks on vital nodes delay the onset of global synchronization. Furthermore, increasing the scale parameter from $s = 0.00565$ to $s = 0.00807$ indicates that structural degradation affects not only the critical threshold but also the geometric sharpness of the synchronization transition.
Additionally, the bottom panel of Fig.~\ref{fig:cdfs} displays the fitting residuals across the coupling range. While the global deviations remain bounded within $\pm 0.02$ ($R^2 > 0.999$), an oscillatory behavior emerges within the transition regime ($\lambda \in [10^{-2}, 4 \times 10^{-2}]$). This localized increase in error reflects subtle asymmetries inherent to the cat-cortex transition, which deviate slightly from the ideal symmetry of the analytical Logistic profile. Notably, these residual oscillations shift toward higher coupling strengths in the perturbed state.

\subsection{Linear Scaling with the Largest Eigenvalue}

In the thermodynamic limit, for the Kuramoto model on complex networks, the critical coupling strength for the onset of synchronization is well established to be inversely proportional to the largest eigenvalue of the adjacency matrix, $\lambda_{c} \propto 1/\Lambda_{\max}$~\citep{restrepo2005, ARENAS2008}. From the perspective of spectral graph theory, $\Lambda_{\max}$ serves as a fundamental measure of global topological cohesion~\citep{van2011graph} that bounds macroscopic dynamical spreading across complex topologies. 
As vital-node degradation suppresses the network's central hubs, this structural damage is reflected in a decrease in the largest eigenvalue. Consequently, the coupling strength required to trigger synchronization increases. Furthermore, because these vital nodes' ability to instantly distribute phase information is compromised, the network undergoes a global lock more slowly than the unperturbed network. Therefore, we hypothesize that both the location parameter ($m$) and the scale parameter ($s$) may depend intrinsically on the largest eigenvalue.

\begin{figure}
    \centering
    \includegraphics[width=0.85\linewidth]{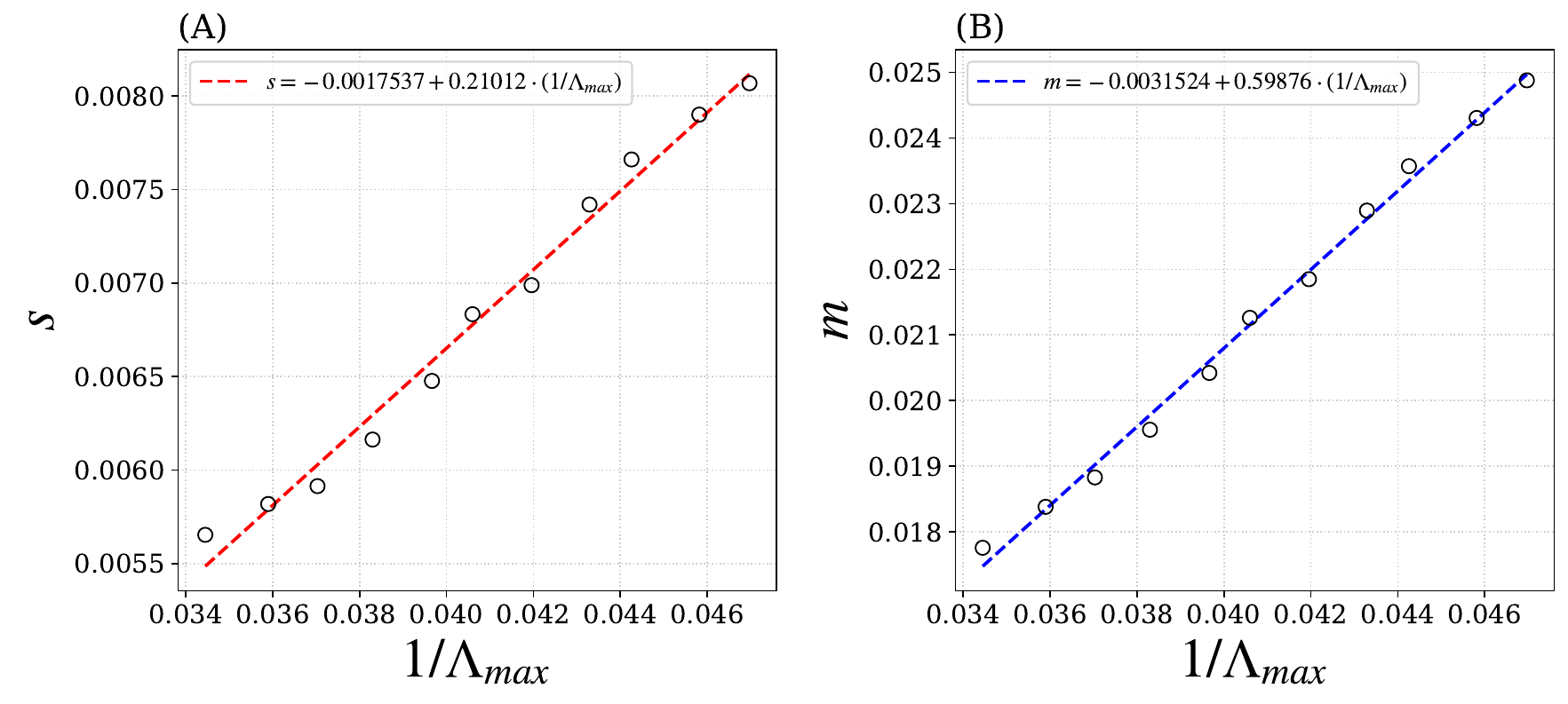}
    \caption{Linear dependence of the Logistic scale parameter $s$ (A) and location parameter $m$ (B) on the inverse spectral radius $1/\Lambda_{\max}$. Data points (open circles) trace the progressive structural degradation of the cat cortex network from left to right, beginning with the intact baseline and cumulatively applying a $50\%$ connection-weight reduction to the top $1$ through $10$ vital nodes following the HITS rank of Table~\ref{tab:rank}.}
    \label{fig:compare}
\end{figure}

To investigate the relation between the macroscopic parameters ($m$ and $s$) and the network's structural properties, we designed a sequential degradation protocol. Starting with the original cat cortex network, we fitted the standard Logistic CDF to the numerical data to establish the parameters $m_0$ and $s_0$. Subsequently, we introduced targeted structural damage by progressively reducing the edge weights of the most vital nodes
ranked via the HITS algorithm according to Table~\ref{tab:rank}. We applied this perturbation cumulatively, starting with the single highest-ranked vital node and scaling up to the top 10 vital nodes. For each configuration, we evaluated the Kuramoto order parameter and fitted the Logistic CDF to extract the corresponding $m$ and $s$ values. We then plotted these parameters against the inverse of the largest eigenvalue ($1/\Lambda_{\max}$) of the corresponding weight matrices.
Since the cat-cortex connectivity matrix is directed and weighted with non-negative entries ($w_{ij} \ge 0$), its eigenvalue spectrum generally contains complex conjugate pairs. However,according to the Perron-Frobenius theorem~\cite{van2011graph} for non-negative strongly connected networks, the spectral radius is guaranteed to be a strictly positive, simple real eigenvalue. 
Fig.~\ref{fig:compare} illustrates the results.

As shown in Fig.~\ref{fig:compare}, both the location ($m$) and scale ($s$) parameters scale linearly with the inverse of the largest eigenvalue as $s=\gamma_{0} + \gamma_{1}\cdot(1/\Lambda_{\max})$ and $m=\beta_{0}+\beta_{1}\cdot(1/\Lambda_{\max})$. This reveals a fundamental property of the perturbed network: i.e., the delay of the synchronization onset and the broadening of the phase transition are not independent phenomena, but rather coupled manifestations of a single structural degradation. Consequently, the phenomenological two-parameter Logistic model reduces to a single-parameter analytical framework.
Therefore, the  order parameter $r_{link}$ for any level of network damage can now be written as a function of the coupling strength $\lambda$ and the network's largest eigenvalue $\Lambda_{\max}$ as:

\begin{equation}
\label{eq:final}
r_{link}(\lambda,\Lambda_{max})= \left[ 1 + \exp\left( \frac{(\beta_0 + \beta_1 / \Lambda_{\max}) - \lambda}{\gamma_0 + \gamma_1 / \Lambda_{\max}} \right) \right]^{-1}
\end{equation}
where $\beta_0 = -0.003826$, $\beta_1 = 0.6144$, $\gamma_0 = -0.002155$ and $\gamma_1 = 0.2194$.

\begin{figure}
    \centering
    \includegraphics[width=0.85\linewidth]{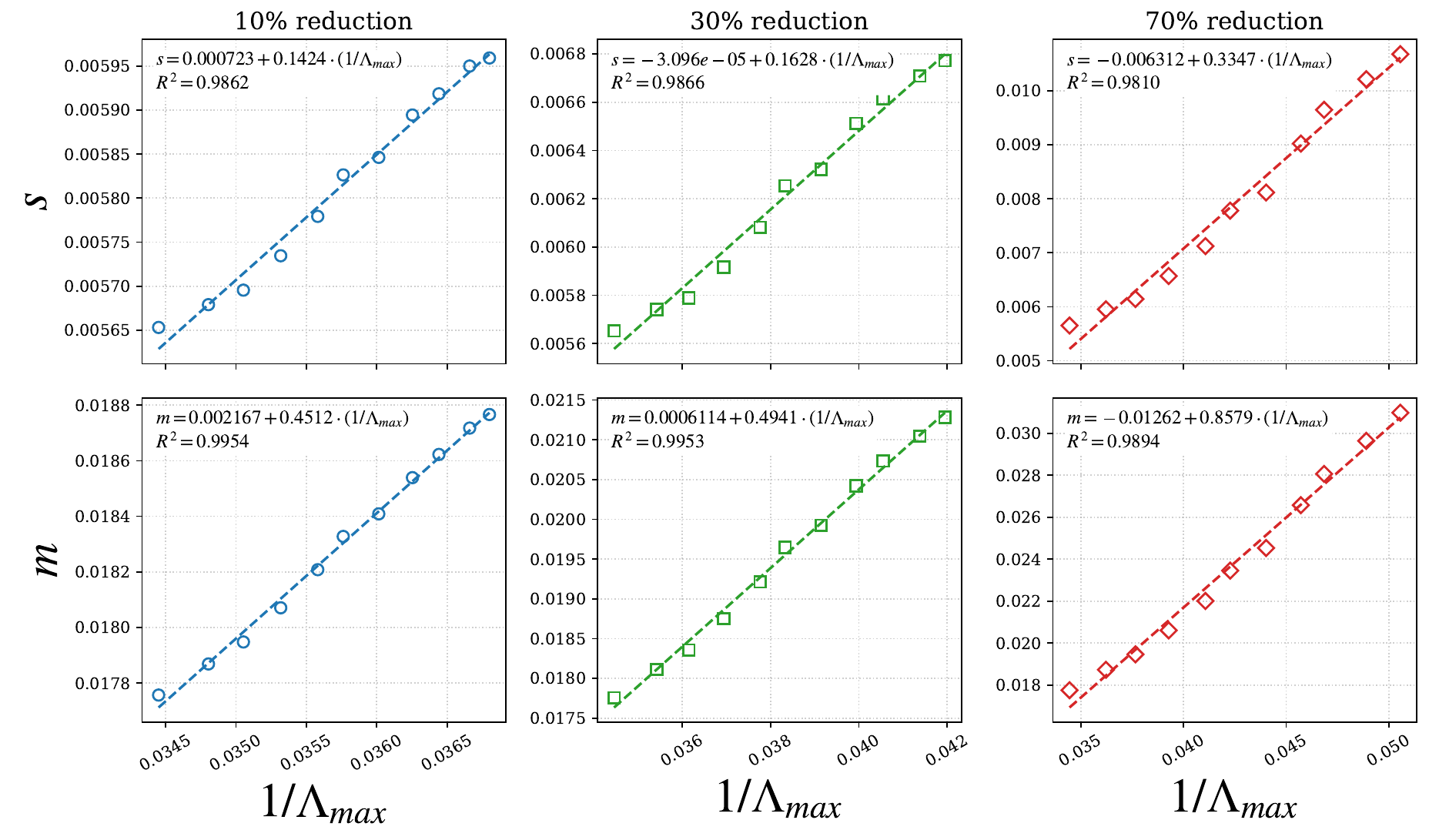}
    \caption{Linear dependence of the Logistic transition parameters $s$ (top row) and $m$ (bottom row) on the inverse spectral radius $1/\Lambda_{\max}$ for edge-weight reductions of $10\%$ (left), $30\%$ (center), and $70\%$ (right). Open symbols denote cumulative perturbations from $0$ to $10$ vital nodes, and dashed lines represent the corresponding linear fits, illustrating how attack intensity modulates the scaling slopes.}
    \label{fig:8}
\end{figure}

We should stress that the empirical constants in Eq.~\ref{eq:final} are strictly valid for a 50$\%$ reduction in the weights of vital nodes. As shown in Fig.~\ref{fig:8}, applying different degradation percentages preserves the linearity of the $(m, s)$ versus $1/\Lambda_{\max}$ relationship, but alters both the slopes and intercepts. Therefore, the damage caused by the structural attack modulates the slope of the spectral scaling.

\subsection{Locating the Peak Vulnerability Under Structural Degradation}

Having established that structural degradation induces coupled, linear shifts in both the synchronization threshold ($m$) and the transition width ($s$), we now seek an analytical expression to locate the exact coupling regime $\lambda_{\mathrm{peak}}$ where the network experiences its highest functional vulnerability.

Following our Logistic approximation we can describe $\Delta r_{link}(\lambda)$ as:

\begin{equation}
\Delta r_{link} =  F_{o}(\lambda) - F_{d}(\lambda). 
\end{equation}
where $F_{o}$ and $F_{d}$ are the CDF approximations (Eq.~\ref{eq:CDF}) of the original and degraded $r_{link}$ in the cat-cortex networks. 

To accurately capture the shifted location of the maximum synchronization drop, we evaluate the transition around the effective midpoint state $(\bar{m}, \bar{s})$, defined as $\bar{m} = (m_{o} + m_{d})/2$ and $\bar{s} = (s_{o} + s_{d})/2$. Expressing the intact and perturbed states symmetrically around this reference midpoint, i.e., $m_{o} = \bar{m} - \Delta m/2$ and $m_{d} = \bar{m} + \Delta m/2$ (and analogously for $\bar{s}$). Then, we can write $\Delta r_{\mathrm{link}}$ as:

\begin{equation}\label{eq:prob}
\Delta r_{\mathrm{link}} = F\left(\lambda; \bar{m} - \frac{\Delta m}{2}, \bar{s} - \frac{\Delta s}{2}\right) - F\left(\lambda; \bar{m} + \frac{\Delta m}{2}, \bar{s} + \frac{\Delta s}{2}\right).
\end{equation}

A first-order multivariate Taylor expansion of the standard Logistic distribution $F(\lambda ; m, s)$ around the effective midpoint state $(\bar{m}, \bar{s})$ yields:

\begin{equation}
\Delta r_{\mathrm{link}} \approx -\Delta m\frac{\partial \bar{F}}{\partial \bar{m}} - \Delta s \frac{\partial \bar{F}}{\partial \bar{s}},
\end{equation}
with $\bar{F} \equiv F(\lambda; \bar{m}, \bar{s})$, and
\begin{subequations}
\begin{align}
\frac{\partial \bar{F}}{\partial \bar{m}} &= -\frac{1}{\bar{s}}\frac{\exp{\left((\bar{m}-\lambda)/\bar{s}\right)}}{\left[1 + \exp{\left((\bar{m}-\lambda)/\bar{s}\right)}\right]^2} = -f(\lambda;\bar{m},\bar{s}),\\
\frac{\partial \bar{F}}{\partial \bar{s}} &= \frac{\exp{\left((\bar{m}-\lambda)/\bar{s}\right)}}{\left[1 + \exp{\left((\bar{m}-\lambda)/\bar{s}\right)}\right]^2}\times\left( \frac{\bar{m}-\lambda}{\bar{s}^{2}}\right) = -f(\lambda;\bar{m},\bar{s})\times\left( \frac{\lambda - \bar{m}}{\bar{s}}\right),
\end{align}
\end{subequations}
where $f(\lambda;\bar{m},\bar{s})$ is the logistic probability density function given by Eq.~\ref{eq:PDF} evaluated at the midpoint parameters. Therefore, Eq.~\ref{eq:prob} is approximated by:

\begin{equation}\label{eq:rfinal}
\Delta r_{\mathrm{link}} \approx f(\lambda;\bar{m},\bar{s})\left[ \Delta m + \Delta s \left( \frac{\lambda - \bar{m}}{\bar{s}}\right)\right].
\end{equation}

Equation~\ref{eq:rfinal} shows that the synchronization drop between the intact and degraded networks behaves as a linear perturbation of the effective logistic susceptibility field, accurately tracking the coupling regime $\lambda_{\mathrm{peak}}$ where the network is most vulnerable. It is worth noting that our analytical model exhibits a localized deviation precisely at the vulnerability peak, where the theoretical curve slightly underestimates the maximum empirical synchronization drop. This peak-amplitude discrepancy arises from the constructive amplification of fitting residuals when subtracting the original and perturbed order parameters ($\Delta r_{\mathrm{link}} = r_0 - r_d$). In this regime, the differential analysis acts as a statistical magnifier, while the analytical model accurately captures the global macroscopic scaling and the exact dynamical location of
$\lambda_{\mathrm{peak}}$; the absolute peak height remains sensitive to structural asymmetries inherent to the finite-size phase transition. However,
the global fit improves  with attack severity ($R^2$ rising from $0.9025$ to $0.9782$) as the macroscopic separation dominates over finite-size fluctuations.

\begin{figure}[H]
    \centering
    \includegraphics[width=0.85\linewidth]{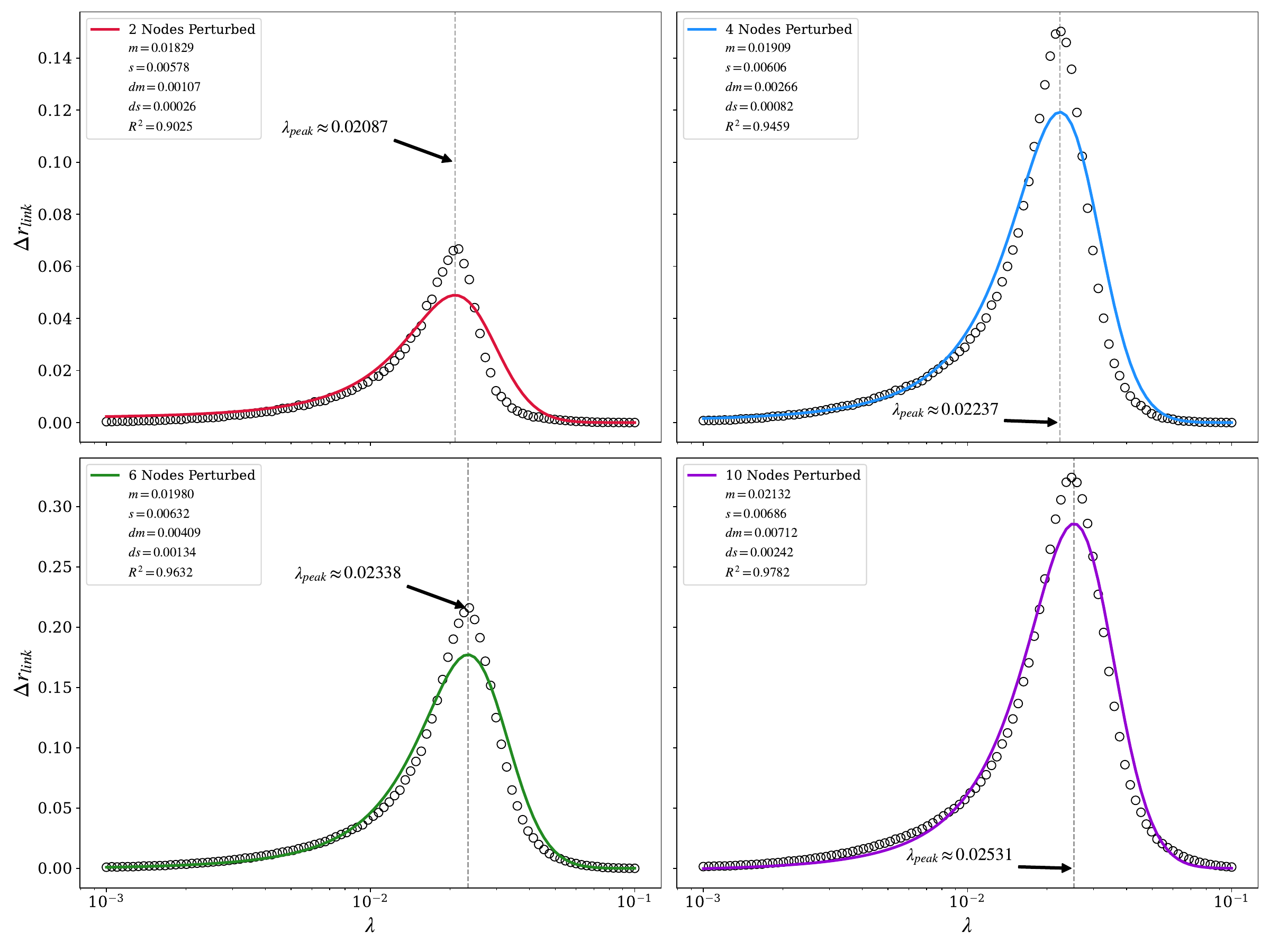}
    \caption{Comparison between the empirical synchronization drop $\Delta r_{\mathrm{link}}(\lambda)$ (open circles) and the centered first-order analytical susceptibility approximation (solid curves, Eq.~\ref{eq:rfinal}) for cumulative attacks targeting $2$, $4$, $6$, and $10$ vital nodes ($50\%$ edge-weight reduction). Vertical dashed lines and arrows highlight the critical coupling of maximum vulnerability ($\lambda_{\mathrm{peak}}$).}
    \label{fig:logistic_PDF}
\end{figure}

\section{Conclusion} \label{sec:conclusions}

This study investigated the emergence and resilience of collective synchronization in the cat cerebral cortex network. We modeled cortical areas as Kuramoto phase oscillators to examine how targeted partial degradation ($ 50\%$ edge-weight reduction) of top-ranked vital nodes alters synchronization dynamics at both macroscopic ($r_{\mathrm{link}}$) and mesoscopic ($r_{ij}$) scales.

We show that the synchronization delay induced by degrading central nodes is a topological feature of the cortical connectome, not an artifact of a specific centrality definition. By comparing different metrics, including HITS, Network Entropy, Delta Entropy, and Adjacency Information Entropy, we demonstrated that suppressing the top-ranked nodes consistently shifts the synchronization transition toward higher coupling regimes. Although the HITS ranking produced a slightly more pronounced shift and revealed at the mesoscopic level ($r_{ij}$) a selective breakdown of inter-modular phase locking, the overall suppression mechanism remains fundamentally consistent across centrality measures.

To analytically characterize this transition, the macroscopic order parameter $r_{\mathrm{link}}(\lambda)$ for both intact and degraded configurations is described by a two-parameter Logistic cumulative distribution function (CDF) governed by a location parameter ($m$) and a scale parameter ($s$). Both parameters scale linearly with the inverse of the largest eigenvalue ($1/\Lambda_{\max}$) of the perturbed adjacency matrix. This scaling demonstrates that targeted topological damage delays the onset of collective synchronization ($m$) and broadens the transition width ($s$) in direct proportion to spectral loss. Additionally, a centered first-order Taylor expansion around the midpoint transition state yields an analytical susceptibility-based approximation for the synchronization drop $\Delta r_{\mathrm{link}}(\lambda)$, accurately identifying the critical coupling regime ($\lambda_{\mathrm{peak}}$) where the network exhibits maximum functional vulnerability.

From a neurobiological perspective, these findings offer insights into neurological disorders characterized by pathological excessive synchronous activity. In this framework, the coupling strength $\lambda$ represents the effective inter-regional synaptic coupling across cortical pathways, with abnormal elevation associated with the onset of epileptic seizures~\citep{Chen2007, Levy2000}. Conversely, targeted partial attenuation of connection weights on vital nodes serves as a computational analog to focal inhibitory interventions or antiepileptic pharmacological modulation, suppressing runaway synchronization without requiring complete structural disconnection. Demonstrating that the topological core governs inter-modular phase locking and determines the coupling regime of peak vulnerability suggests that future strategies may benefit from targeting high-capillarity structural hubs.

Beyond the specific case of the cat connectome, the observation that the macroscopic synchronization curve $r_{\mathrm{link}}(\lambda)$ follows a symmetric Logistic CDF raises a broader question for complex network theory: do other real-world networks exhibit similar Logistic behavior, or do distinct network architectures require alternative statistical distributions to describe their synchronization transitions? While the modular architecture of the cat cortex produces a symmetric sigmoid well represented by the Logistic distribution, empirical networks with different structural properties, such as scale-free degree heterogeneity, strong core-periphery asymmetry, or pronounced hierarchical clustering, may display skewed or abrupt transitions better described by other CDF families. Investigating how different topological classes map to distinct parametric transition curves offers a promising dynamical counterpart to information-theoretic network classification frameworks~\citep{wiedermann2017mapping, freitas2019detailed}. Ultimately, integrating spectral scaling laws with the functional taxonomy of synchronization CDFs could offer a robust tool for distinguishing real-world networks and relating structural complexity to collective dynamical behavior.

Finally, some methodological limitations of the present study naturally point toward promising extensions. First, while the classical parcellation of the cat cortex ($N=53$ macroscopic cortical areas) provides a well-established benchmark for modular brain architecture, validating the Logistic parameterization and the $1/\Lambda_{\max}$ spectral scaling on high-resolution empirical connectomes (e.g., human and non-human primate networks with hundreds to thousands of parcellated regions) will be essential to assess finite-size effects and scale invariance. Second, our dynamical formulation uses the standard noiseless Kuramoto model with instantaneous interactions; incorporating finite axonal conduction delays and inter-regional stochastic noise will test whether the observed susceptibility peak ($\lambda_{\mathrm{peak}}$) and inter-modular desynchronization mechanisms persist under more biophysically realistic neural dynamics.

\section*{Acknowledgments}
This work was made possible with the financial support of the Coordenação de Aperfeiçoamento de Pessoal de Nível Superior (CAPES) and Fundação do Estado de Goiás (FAPEG) - Process Number: 202610267000738.
(Brazilian Government Agencies)

\newpage
\bibliography{sample} 
\end{document}